\documentclass[aps,prd,twocolumn,superscriptaddress,nofootinbib]{revtex4-2}

\usepackage[margin=2.4cm]{geometry}
\usepackage{amsmath,amssymb,bm}
\usepackage{booktabs}
\usepackage{microtype}
\usepackage[hidelinks]{hyperref}
\usepackage{enumitem}
\usepackage{xcolor}
\usepackage{mathtools}
\usepackage{multirow}
\usepackage{booktabs}
\usepackage{float}
\usepackage{subcaption}

\begin{document}
\title{Detecting memorization in jet generative models with neural scaling laws}

\author{Gregor Kasieczka}
\email{gregor.kasieczka@uni-hamburg.de}
\affiliation{Institut f\"ur Experimentalphysik, Universit\"at Hamburg, 22761 Hamburg, Germany}

\author{Ian Pang}
\email{ypang4@ua.edu}
\affiliation{Department of Physics and Astronomy, University of Alabama, Tuscaloosa, AL 35487, USA}
\affiliation{Fermi National Accelerator Laboratory, Batavia, IL 60510, USA}
\affiliation{NHETC, Department of Physics and Astronomy, Rutgers University, Piscataway, NJ 08854, USA}

\author{Agni Purani}
\email{agni.purani@rutgers.edu}
\affiliation{NHETC, Department of Physics and Astronomy, Rutgers University, Piscataway, NJ 08854, USA}

\author{David Shih}
\email{shih@physics.rutgers.edu}
\affiliation{NHETC, Department of Physics and Astronomy, Rutgers University, Piscataway, NJ 08854, USA}
\date{\today}

\newcommand{\gfour}{\mathrm{G4}}
\newcommand{\fast}{\mathrm{fast}}
\newcommand{\AUC}{\mathrm{AUC}}
\newcommand{\Rb}{R_{B}}

\begin{abstract}
    Given the rapid adoption of  generative models across many areas of high energy physics, developing an understanding of their properties and shortcomings, especially in high-dimensional spaces, is of paramount importance.
    Building on work on scaling laws for neural networks, we introduce a test that identifies memorization of training events by a generative model. This {\it kink test} relies on a telltale deviation in the scaling of an additional classifier model when training on synthetic data (over)sampled from a generative model.
    Applying this test to generative models for jets at the LHC, we find evidence for memorization in models based on the autoregressive GPT architecture, but not models based on conditional flow matching. This confirms previous evidence for memorization and overfitting from earlier studies of the performance gap between state-of-the-art classifiers and the Neyman-Pearson optimal classification score. 
    Our results further underscore how subtle and difficult to detect memorization can be in high-dimensional generative models, and the importance of carefully validating their performance.
    
\end{abstract}

\maketitle

\section{Introduction}
\label{sec:intro}

Generative models are now widely used in LHC physics applications such as fast detector simulation, event generation, unfolding and anomaly detection~\cite{Krause:2026ayh,butter_ml_eventgen_2023}. A basic question for any such model is whether it has learned the underlying distribution or partly memorized the training dataset. In a small number of dimensions, memorization might be detected by comparing histograms of generated and training samples. However, jets and events live in hundreds or thousands of dimensions, where memorized structure can be invisible in any single hand-crafted observable. In this paper, we propose a test for the presence of overfitting artifacts in generative models in high-dimensional phase spaces that requires only generated samples and the size of the generator's training dataset. 

The test rests on a simple argument: structure in the generated distribution can only be resolved by a classifier whose training sample probes it densely enough. Consider a classifier trained to separate a generated dataset from a second sample that does not share its generator's training set, such as an independent sample of real data or samples from a generator trained on a different training set. A generator that memorizes its training dataset would acquire structure on the scale of the spacing between data points. At the risk of oversimplifying, overfitting and memorization in a generative model would suggest that the learned density reduces to a sum over smeared out delta functions centered on jets from the training sample. A classifier trained on generated samples would only be able to resolve such structure once its training data probes it about as densely as the generator's training dataset did, and even then it would learn it slowly due to spectral bias~\cite{rahaman2019spectral}. The controlling variable would therefore be the oversampling ratio $r = N_{\rm clf}/N_{\rm train}$, where $N_{\rm clf}$ is the number of generated jets used to train the classifier and $N_{\rm train}$ is the number of jets used to train the generator.

This argument, combined with the empirical fact of neural scaling laws~\cite{kaplan2020scaling,hoffmann2022training,caballero_broken_2023}, makes a definite prediction of how a classifier trained on generated jets improves with the number of generated jets. In the undersampled regime, $r \ll 1$, the classifier can only access the smooth, dominant structure of the generated density. Its loss should then decrease as it would for any well-behaved distribution, following the power-law scaling observed in studies of jet classifiers~\cite{vigl_neural_2026, cms_collaboration_scaling_2026, ATL-SOFT-PUB-2026-002}. As $r$ approaches 1, the classifier starts to see enough generated jets to sample the memorized structure repeatedly so that the structure becomes learnable and opens up additional separation. The classifier's loss should therefore fall below the extrapolation of its undersampled trend, marking the onset of a second regime. The resulting dependence on dataset size should therefore deviate from a single power law, with the deviation setting in at an oversampling ratio of order one. In other words, there should be a {\it kink} or a break in the power law around $r\sim 1$. A generator that does not memorize its training data should show no such deviation, the classifier loss following a single power law across the full range of $r$. Limited classifier capacity also bends the scaling curve, but it makes the loss level off rather than fall faster, so the two effects can in principle be told apart.

We develop and validate the idea of this {\it kink test}\footnote{A related test was performed in Ref.~\cite{pang_surfing_2025}, varying $N_{\rm train}$ at fixed $N_{\rm clf}$. Since lowering $N_{\rm train}$ also changes the generator and how strongly it overfits, that test could not separate the effect of the oversampling ratio from that of the changing generator. The kink test instead varies $N_{\rm clf}$ for a fixed generator.} on a case where overfitting artifacts have previously been suspected of playing a role: the question of how close modern jet taggers are to the fundamental limit set by the Neyman-Pearson (NP) lemma~\cite{neyman_pearson_1933}. Since the true likelihood of jets is intractable, even in simulation, this question can never be completely settled on purely theoretical grounds,\footnote{See however \cite{larkoski_binary_nlo_2024,larkoski_top_likelihood_2024} for theoretical approaches in various approximations.} but evidence for it can be gathered via different empirical tests. Ref.~\cite{geuskens_fundamental_2025} trained autoregressive GPT models~\cite{radford2019language,finke_language_2023} with tractable likelihoods on top and QCD jets from the \textsc{JetClass} dataset~\cite{qu_2022_6619768} and found that the NP-optimal ROC curve far exceeds the performance of state-of-the-art taggers trained on the same GPT generated jets. 
Using the SUrrogate ReFerence (SURF) method,
 Ref.~\cite{pang_surfing_2025} found that a GPT model trained on samples from an EPiC-FM flow-matching surrogate model --- for which the likelihood is known --- strongly inflated the separation encoded in the surrogate. Since the GPT model was found to overfit quickly, 
it was hypothesized that the large initial classifier-to-NP gap was due to memorization artifacts of the GPT generator rather than limitations of the taggers.  Because the top and QCD training jets differ, memorized structure would add spurious separation that the NP-optimal test exploits fully but that classifiers trained on fewer generated jets cannot resolve.

In this paper, we apply the kink test to both GPT and EPiC-FM 
jet generative models. We train each on a fixed number $N_{\rm train}=10^6$ of top and QCD jets, so that its artifacts are fixed, and then scan the oversampling ratio from $r = 10^{-2}$ to $r = 10^{2}$ by varying only the number $N_\mathrm{clf}$ of sampled jets that the classifier is trained on. 

For classifiers trained on EPiC-FM-generated jets, the loss follows a single power law with an asymptote over the full range $10^{-2} < r < 10^{2}$. For GPT-generated jets, a single power law fit fails at every classifier size. A broken power law describes the data well, and when the break position is left free it lies near $r \approx 1$, as predicted by the memorization hypothesis. 

To check whether the observed scaling behaviors are truly due to the amount of data being (over)sampled rather than classifier capacity, we also investigate the dependence of the loss on classifier model size at each dataset size.
We find that the smooth power law scaling of EPiC-FM and the broken power law scaling of GPT models persist when the loss is extrapolated to infinite classifier size, ruling out the possibility that our results are being biased by classifier capacity. 

Additional tests we perform include conducting the kink test with a smaller $N_{\rm train}=10^5$ and seeing that the break in the GPT power law indeed tracks $N_{\rm train}$ and stays at $r\approx 1$; and verifying that the outcome of the kink test is robust to the choice of classifier architecture.  

Beyond confirming the mechanism behind the inflated GPT ROC curves, this new test has wider consequences. First, unlike SURF, the deviation from power-law scaling requires only generated samples and the size of the generator's training set, and therefore applies to any generator. Second, it complements generative amplification~\cite{butter_ganplifying_2021,calomplification_2022,bahl_forecasting_2025}. Full phase space classifier tests find amplification factors well below unity even for state-of-the-art generators~\cite{bahl_forecasting_2025}. Such tests are designed to measure all differences between generated and true samples, but our results show that memorized structure can be present yet largely invisible to classifiers below $r \sim 1$.

The paper is organized as follows. Section~\ref{sec:setup} describes the generators, the classifier, and the training procedure. In Section~\ref{sec:results}, we present the results of the scaling law fits. We then discuss the implications of our results for the evaluation of generative models and for generative amplification in Section~\ref{sec:discussion}. We conclude with an outlook in Section~\ref{sec:conclusions}.

\section{Setup}
\label{sec:setup}

\subsection{Generative models}

We study top-versus-QCD tagging on jets sampled from two generative models, both trained on top jets from $t\bar{t}$ events and QCD jets from $Z(\to\nu\bar{\nu})+\text{jets}$ events in \textsc{JetClass}~\cite{qu_2022_6619768}. We retain up to 40 constituents per jet and follow the generator setup of Ref.~\cite{pang_surfing_2025}. 

The first generator, which we refer to as EPiC-FM, uses conditional flow matching (CFM)~\cite{albergo2022building,lipman2022flow,tong2023improving} with the permutation-equivariant EPiC-FM architecture~\cite{Buhmann:2023zgc,Birk:2023efj}. It describes a jet by the continuous features $(p_T,\eta_{\rm rel},\phi_{\rm rel})$ of its constituents, stored in an array $\mathbf{x}\in\mathbb{R}^{40\times3}$ together with a mask $\mathbf{m}\in\{0,1\}^{40}$ that marks the constituents present. The network learns a velocity field $\mathbf{u}_\theta(\mathbf{x}_t,t;c,N)$, conditioned on the jet class $c$ and multiplicity $N$, that transports Gaussian noise $\mathbf{x}_0$ at $t=0$ into a training jet $\mathbf{x}_1$ at $t=1$. It is trained by regressing the velocity along a path $\mathbf{x}_t$ between the two,
\begin{equation}
\mathcal{L}_{\rm CFM}
=\mathbb{E}\!\left[
\left\|\mathbf{u}_\theta(\mathbf{x}_t,t;c,N)-\dot{\mathbf{x}}_t\right\|_{\mathbf m}^{2}
\right],
\end{equation}
where $\|\cdot\|_{\mathbf m}^{2}$ is the mean squared error over the constituents present. To generate a jet, we sample $N$ from the multiplicity distribution of its class in the training data, draw Gaussian noise for $N$ constituents, and integrate $d\mathbf{x}_t/dt=\mathbf{u}_\theta$ from $t=0$ to $t=1$.

The second generator, which we refer to as GPT, is an autoregressive transformer based on the Hugging Face implementation of GPT-2~\cite{wolf2020transformers,radford2019language}, with separate models for top and QCD jets. It treats a jet as a sequence of constituents ordered by decreasing $p_T$. Each constituent is mapped to one token by binning $\log p_T$ into 40 bins and each angular coordinate into 30 bins, with one overflow bin per feature. The resulting $41\times31\times31$ grid gives $39\,401$ constituent tokens, to which we add start, end and padding tokens. Starting from the start token, the model predicts each token $z_i$ from the preceding tokens $z_{<i}$ and is trained with the next-token cross-entropy,
\begin{equation}
\mathcal{L}_{\rm GPT}
=\mathbb{E}_{z,i}\!\left[-\log p_\theta(z_i\mid z_{<i})\right],
\end{equation}
where the average runs over constituent and end tokens but not padding. We generate a jet by sampling one token at a time until the end token appears or the jet reaches 40 constituents. Its likelihood is the product of the conditional probabilities of its tokens.

Both generators are trained on the same $N_{\rm train}=10^6$ \textsc{JetClass} jets per class, and we keep the checkpoint with the lowest validation loss. The generators are then held fixed throughout the classifier study. Each produces $100.5$ million jets per class, of which up to $99$ million are used for classifier training, $0.5$ million for validation and $1$ million for testing. We vary the classifier training size $N_{\rm clf}$ from $10^4$ to $9.9\times10^7$ jets per class, spanning oversampling ratios from $r=10^{-2}$ to approximately $10^{2}$. For each generator, all classifier training sizes therefore probe the same generated distribution. Sec.~\ref{app:smallNtrain} repeats the study with generators trained on $N_{\rm train}=10^5$ jets per class.

\subsection{Classifier}

The nominal classifier architecture that the main results in the paper are based on is a GPT-2-style transformer. The classifier applies causal attention to the $p_T$-ordered sequence and predicts the class from the final hidden state at the end-of-sequence position. This choice was originally motivated by the fact that GPT-generated jets are tokenized and not necessarily permutation-symmetric, so it was felt that this architecture was best suited for discovering the memorization artifacts in the GPT jets. To verify that this choice does not bias us against finding broken power laws in EPiC-FM jets, we also repeat the kink test with the \textsc{OmniLearned}-small classifier architecture, see Sec.~\ref{sec:omnilearnedsmall}.

The nominal classifier acts on a sequence of $d_{\rm model} = 48$ dimensional vectors, so each jet constituent must first be mapped to such a vector by an input embedding. This embedding is learned together with the classifier, and its form depends on the jet representation. For GPT jets, the embedding is a lookup table that assigns a trainable vector to each token, including the start, end and padding tokens. For EPiC-FM jets, a two-layer multilayer perceptron maps the three features of each constituent to $d_{\rm model}$ dimensions. Since this provides no vectors for the start, end, and padding positions, we add a type embedding: four trainable vectors, one each for constituent, start, end, and padding positions, which is added to the constituent vectors and forms the entire input at the other positions. Finally, since attention by itself does not depend on the order of the inputs, we add a positional embedding that, as in GPT-2, assigns a trainable vector to each of up to 42 positions, namely up to 40 constituents plus the start and end positions. Apart from the input and type embeddings, the classifiers are identical for GPT and EPiC-FM jets.

We label the models by their non-embedding parameter count $N_{\rm non-embed}$. The nominal model used in this work consists of four transformer block layers, each with four attention heads, with a total of $N_{\rm non-embed}=10^5$. The classifier head is a single linear layer with 2 outputs, applied to the end token's final hidden state.

We train the nominal classifier to convergence with binary cross-entropy loss  under an early-stopping criterion, allowing the training compute to vary across configurations. We use the Lion optimizer~\cite{chen2023symbolic}, a linear warmup, and a global batch size of 1024 jets (Table~\ref{tab:training_setup}). If training diverges at the start, we halve the learning rate and retry until training is stable.

We perform the training in three phases. After warmup, the first phase holds the learning rate fixed. Each of the next two phases starts from the preceding phase's best validation checkpoint and anneals the learning rate toward one tenth and one hundredth of the initial stable rate, respectively. We apply early stopping to each phase using the validation loss, with the patience set by $N_{\rm clf}$ (Table~\ref{tab:patience}). We report the test loss of the checkpoint with the lowest validation loss across all three phases. Due to computational constraints, each generator has one classifier training run per $N_{\rm clf}$.

\begin{table}[h]
\centering
\caption{Training setup for the nominal classifier.}
\label{tab:training_setup}
\small
\begin{tabular}{ll}
\toprule
Setting & Value \\
\midrule
Optimizer                       & Lion, $(\beta_1,\beta_2) = (0.9, 0.99)$ \\
LR, EPiC-FM jets             & $5\times10^{-5}$ \\
LR, GPT jets               & $1.5\times10^{-4}$ \\
LR, GPT (largest model) & $10^{-4}$ \\
Warmup                          & 5000 steps \\
Weight decay                    & 0.5 \\
Global batch                    & 1024 \\
Phase 1 LR                        & constant LR \\
Phase 2 LR                        & LR/10 \\
Phase 3 LR                        & LR/100 \\
\bottomrule
\end{tabular}
\end{table}

\begin{table}[h]
\centering
\caption{Early-stopping patience for the nominal classifier in units of optimizer steps for each $N_{\rm clf}$.}
\label{tab:patience}
\small
\begin{tabular}{rcc}
\toprule
$N_{\rm clf}$ & Phase 1 \& 2 & Phase 3 \\
\midrule
10k  & 1{,}250  & 1{,}250  \\
30k  & 1{,}250  & 1{,}250  \\
100k & 2{,}500  & 2{,}500  \\
300k & 4{,}000  & 4{,}000  \\
1M   & 20{,}000 & 10{,}000 \\
3M   & 30{,}000 & 10{,}000 \\
10M  & 36{,}000 & 12{,}000 \\
30M  & 48{,}000 & 16{,}000 \\
99M  & 60{,}000 & 20{,}000 \\
\bottomrule
\end{tabular}
\end{table}

In Sec.~\ref{sec:modelsize} and Appendix~\ref{app:model_sizes} we also consider other model sizes ranging from $N_{\rm non-embed}=10^4$ to $N_{\rm non-embed}=2\times10^8$ (Table~\ref{tab:models}).

\section{Results}
\label{sec:results}

\begin{figure}[tbp]
    \centering
    \begin{subfigure}{\linewidth}
        \centering
        \includegraphics[width=\linewidth]{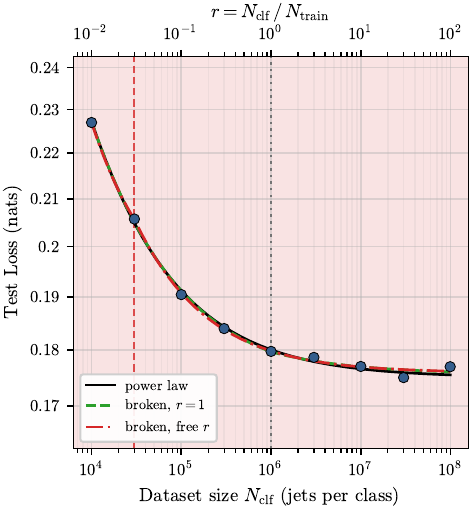}
        \caption{EPiC-FM jets}
        \label{fig:broken_fm}
    \end{subfigure}\\[4pt]
    \begin{subfigure}{\linewidth}
        \centering
        \includegraphics[width=\linewidth]{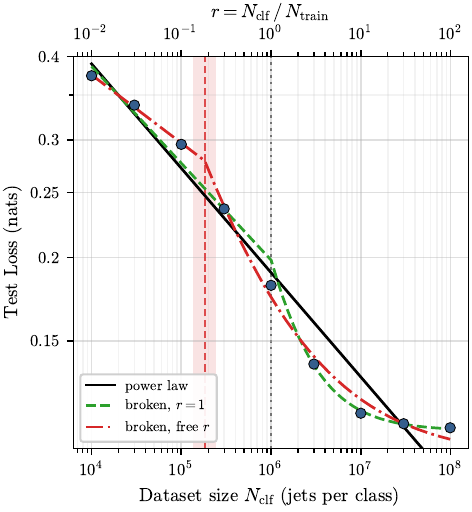}
        \caption{GPT jets}
        \label{fig:broken_gpt}
    \end{subfigure}
    \caption{Fitting simple power law (black solid line), a broken power law with break at $r=1$ (green dashed line), and with break as a free parameter (red dot-dashed line) for test loss of nominal classifier vs dataset size. The three fits are shown for (a) EPiC-FM jets and (b) GPT jets. The shaded region is the $1\sigma$ fit uncertainty on the break.}
    \label{fig:broken}
\end{figure}

\subsection{The kink test}
\label{sec:mainresult}

In this subsection we carry out the kink test with all the nominal settings. The kink test requires only samples from the generative model and the number $N_{\rm train}$ of reference samples that the generative model was trained on. It does not require access to those reference samples themselves. 

With $N_{\rm clf}$ samples from the generative model spanning a range of oversampling factors $r=N_{\rm clf}/N_{\rm train}$ from $r\ll 1$ to $r\gg 1$, we train the classifier from scratch to convergence for each choice of $N_{\rm clf}$. 

Fig.~\ref{fig:broken} shows the classifier test loss as a function of $N_{\rm clf}$, for jets sampled from the EPiC-FM generative model (top) and from the GPT generative model (bottom). 
First consider the actual observations (solid dots): 
We see EPiC-FM the former smoothly asymptoting to a loss floor as the number of training jets is increased, while the GPT model latter  exhibits a kinked behavior around $r\approx 1$.

We can make this much more precise by drawing on the literature on neural scaling laws~\cite{kaplan2020scaling,hoffmann2022training,caballero_broken_2023}. 
The test loss has been observed to follow approximate power-law scaling with model size and training-set size across several domains~\cite{hestness2017deep,kaplan2020scaling,rosenfeld2019constructive,hoffmann2022training}, including jet tagging~\cite{Batson:2023ohn,vigl_neural_2026,cms_collaboration_scaling_2026,ATL-SOFT-PUB-2026-002}. 

We say a model exhibits power-law scaling behaviour if its test loss as a function of the number of training samples can be described by a single function of the form:
\begin{equation}
  L(N_{\rm clf}) = L_0 + B\, N_{\rm clf}^{-\beta},
  \label{eq:pl}
\end{equation}
where the asymptote $L_0$ absorbs the levelling off and characterizes the loss floor for this model architecture and size. These are the solid lines in Fig.~\ref{fig:broken}. By eye, it is already clear that EPiC-FM shows power law scaling, while the GPT model does not.

A broken power law, 
\begin{equation}
  L(N_{\rm clf}) =
  \begin{cases}
    L_1 + B_1\, N_{\rm clf}^{-\beta_1} , & r \le 1 , \\[3pt]
    L_0 + B_2\, N_{\rm clf}^{-\beta_2} , & r > 1 ,
  \end{cases}
  \label{eq:bpl}
\end{equation}
where continuity at the break fixes
\begin{equation}
  B_2 = N_{\rm train}^{\beta_2}\left( L_1 - L_0 + B_1 N_{\rm train}^{-\beta_1} \right) .
  \label{eq:bpl_cont}
\end{equation}
with its break fixed at $r=1$ (dashed green curves in Fig.~\ref{fig:broken}) better captures the scaling behavior seen in GPT, while for EPiC-FM this gives no improvement relative to the power law. This is consistent with the memorization picture described in the Introduction: in the undersampled regime the classifier can only learn the smooth structure of the generated density, and once it is trained on more generated jets than the generator saw, the memorized structure becomes learnable and the loss enters a second scaling regime.

Fixing the break at $r=1$, however, assumes the break position that this picture predicts. To test the prediction, we instead leave the break position free (Fig.~\ref{fig:broken}). For GPT, we find that the fitted break positions are close to 1. For EPiC-FM the fitted break point is poorly constrained, as expected if no change in scaling is present. Overall, this further strengthens the case for the hypothesis that GPT jets are at least partially memorizing the training data, whereas EPiC-FM jets are not. 

In the following subsections, we will demonstrate the robustness of the kink test by performing additional experiments that vary the classifier model size, architecture, and number of jets that the generative models were trained on. 

\subsection{Dependence on classifier model size}
\label{sec:modelsize}

Our main results were based on the nominal classifier model which has $N_{\rm non-embed}=10^5$ non-embedding parameters. Here we explore other model sizes and show that our conclusions for both GPT jets and EPiC-FM jets are valid for a wide range of model sizes ranging from $N_{\rm non-embed}=10^4$ to $N_{\rm non-embed}=2\times 10^8$. 
The complete results for other model sizes are shown in Appendix~\ref{app:model_sizes}. Here we summarize the findings. For each classifier size, we find the same qualitative behavior: EPiC-FM losses vs.\ oversampling factor are smooth and well-described by single power laws, while each GPT loss curves shows a clear preference for a broken power law with a break always at $r\sim 1$.

\begin{figure}[tbp]
    \centering
    \includegraphics[width=\linewidth]{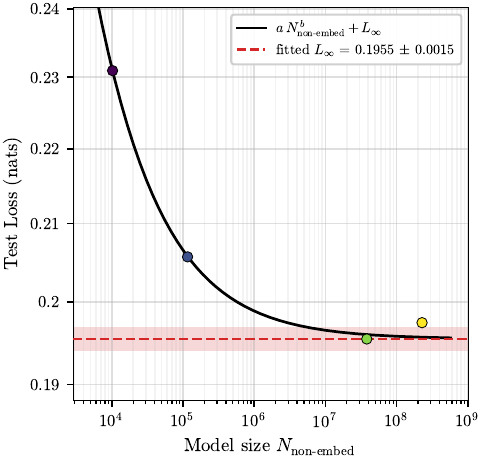}
    \caption{Estimating the loss floor ($L_\infty$) by fitting a power law for loss vs model size, with the fit uncertainty on the asymptote.}
    \label{fig:modelsizeeg}
\end{figure}

\begin{figure}[tbp]
    \centering
    \begin{subfigure}{\linewidth}
        \centering
        \includegraphics[width=\linewidth]{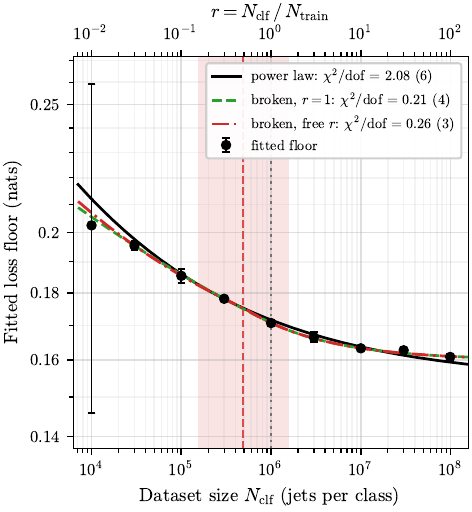}
        \caption{EPiC-FM jets}
        \label{fig:extrapolated_fm}
    \end{subfigure}\\[4pt]
    \begin{subfigure}{\linewidth}
        \centering
        \includegraphics[width=\linewidth]{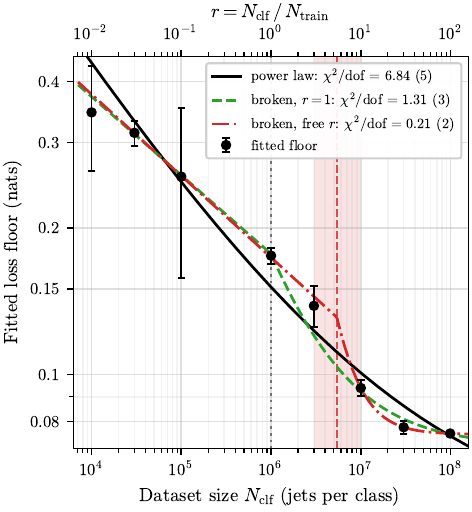}
        \caption{GPT jets}
        \label{fig:extrapolated_gpt}
    \end{subfigure}
        \caption{Fitting simple power law (black solid line), a broken power law with break fixed at r = 1 (green dashed line), and with the break as a free parameter (red dot-dashed line) for $L_\infty$ vs dataset size. The three fits are shown for (a) EPiC-FM jets and (b) GPT jets. The shaded region is the $1\sigma$ fit uncertainty on the break.
    }
    \label{fig:extrapolated}
\end{figure}

For EPiC-FM, the absence of a break could also mean that our classifiers are too small to detect one. To check that our conclusions holds beyond classifier sizes we trained, we extrapolate the losses at each $N_{\rm clf}$ to infinite model size by fitting a power law with an asymptote $L_\infty$ to the loss as a function of $N_{\rm non-embed}$. An example of this extrapolation is shown in  Fig.~\ref{fig:modelsizeeg} for classifiers trained on $N_{\rm clf}=3 \times 10^4$ EPiC-FM generated jets per class. 

Fig.~\ref{fig:extrapolated} shows $L_\infty$ as a function of $N_{\rm clf}$. For EPiC-FM, a power law still describes the data adequately ($\chi^2/{\rm dof} = 2.08$), so the additional parameters of a broken power law are not needed. For GPT, a power law is still strongly disfavored ($\chi^2/{\rm dof} = 6.84$), while broken power law at $r=1$ describes the data well ($\chi^2/{\rm dof} = 1.31$ with the break fixed at $r = 1$).\footnote{Since the uncertainties on $L_\infty$ come from the model-size fits alone, we treat these $\chi^2$ values as indicative rather than as precise measures of goodness of fit. } 

\subsection{Dependence on classifier architecture}
\label{sec:omnilearnedsmall}
Our studies so far have focused on a particular classifier architecture based on the GPT-2 transformer. Here we check that our results do not depend on the choice of classifier architecture by repeating the scan over oversampling factor using a different classifier architecture based on \textsc{OmniLearned}-small~\cite{bhimji_omnilearned_2026}. While \textsc{OmniLearned} was trained as a foundation model on many different HEP datasets, here we are interested in what the model learns from the sampled jets specifically, so we trained \textsc{OmniLearned}-small from scratch. The classifier was trained according to Table ~\ref{tab:training_setup_omnilearned_scratch}. As with the nominal classifier, we train \textsc{OmniLearned}-small in three phases and apply early stopping to each phase using the validation loss, with the patience set by $N_{\rm clf}$ (Table~\ref{tab:patienceomni}).

\begin{figure*}[tbp]
    \centering
    \begin{subfigure}{0.49\textwidth}
        \centering
        \includegraphics[width=\linewidth]{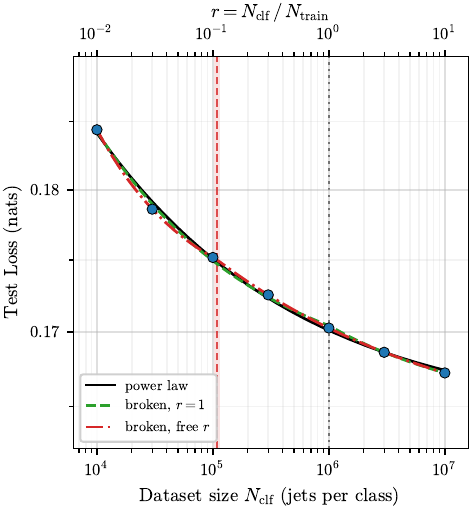}
        \caption{EPiC-FM}
        \label{fig:broken_fm_Omni}
    \end{subfigure}\hfill
    \begin{subfigure}{0.49\textwidth}
        \centering
        \includegraphics[width=\linewidth]{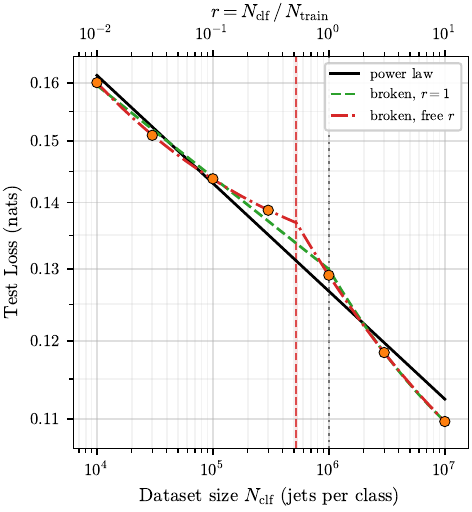}
        \caption{GPT}
        \label{fig:broken_gpt_Omni}
    \end{subfigure}
    \caption{Fitting simple power law (black solid line), a broken power law with break fixed at r = 1 (green dashed line), and with the break as a free parameter (red dot-dashed line) test loss for \textsc{OmniLearned}-small classifier vs dataset size. The three fits are shown for (a) EPiC-FM jets and (b) GPT jets.}
    \label{fig:Omnilearned}
\end{figure*}

Fig.~\ref{fig:Omnilearned} shows the results. For GPT, the broken power law is again clearly preferred over the single power law, and the fitted break is at $r\sim 1$. For EPiC-FM, the single and broken power laws coincide, and a single power law describes the data across the full range. This provides evidence that the kink test is robust against choices of classifier architecture.

\begin{table}[h]
\centering
\caption{Training setup for \textsc{OmniLearned}-small trained from scratch.}
\label{tab:training_setup_omnilearned_scratch}
\small
\begin{tabular}{ll}
\toprule
Setting & Value \\
\midrule
Optimizer                       & Lion, $(\beta_1,\beta_2) = (0.95, 0.98)$ \\
LR, backbone               & $10^{-4}$ \\
LR, head        & $5\times10^{-4}$ \\
Warmup                          & $\min(1000,\,2N_{\rm eval})$ steps \\
Weight decay                    & 0 \\
Dropout                         & 0 \\
Global batch                    & 256 \\
Phase 1 LR                        & constant LR \\
Phase 2 LR                        & LR/10 \\
Phase 3 LR                        & LR/100 \\
\bottomrule
\end{tabular}
\end{table}

\begin{table}[h]
\centering
\caption{Early-stopping patience for \textsc{OmniLearned}-small trained from scratch in units of optimizer steps for each $N_{\rm clf}$.}
\label{tab:patienceomni}
\small
\begin{tabular}{rcc}
\toprule
$N_{\rm clf}$ & Phase 1 \& 2 & Phase 3 \\
\midrule
10k  & 1{,}000   & 1{,}000   \\
30k  & 1{,}180   & 1{,}180   \\
100k & 3{,}910   & 3{,}910   \\
300k & 11{,}720  & 11{,}720  \\
1M   & 39{,}070  & 39{,}070  \\
3M   & 100{,}000 & 100{,}000 \\
10M  & 100{,}000 & 100{,}000 \\
\bottomrule
\end{tabular}
\end{table}

\subsection{Dependence on  $N_{\rm train}$}
\label{app:smallNtrain}
\label{app:small_ntrain}

Finally, we examine how the kink test performs with a different number $N_{\rm train}$ of jets that the generative models are trained on. While it would have been interesting to study a larger value of $N_{\rm train}$ than the nominal $N_{\rm train}=10^6$ value, it would have been computationally prohibitive to reach the desired oversampling factors in this work. So instead we chose to explore a lower value $N_{\rm train}=10^5$. While this probably increases the statistical noise on the outcome to some extent, the scaling behavior still comes out clear and unambiguous. 

After retraining the EPiC-FM and GPT models on $N_{\rm train} = 10^5$ jets, we repeated the scan over $10^{-2}<r<10^2$ for the nominal GPT-2-style classifier considered in Sec.~\ref{sec:mainresult}. The classifier training follows Sec.~\ref{sec:setup}, except for the learning rates, which we retuned for the smaller dataset and list in Table~\ref{tab:training_setup_100k}.

\begin{figure*}[tbp]
    \centering
    \begin{subfigure}{0.49\textwidth}
        \centering
        \includegraphics[width=\linewidth]{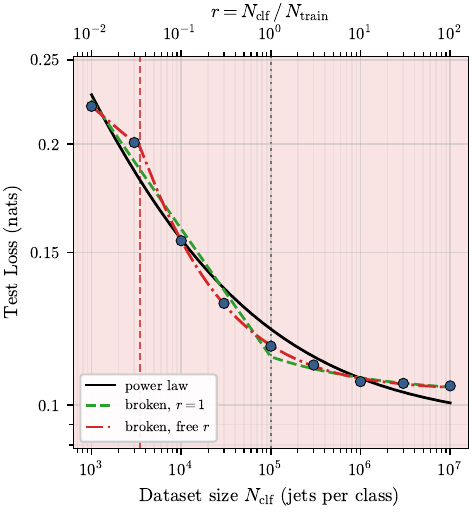}
        \caption{EPiC-FM}
        \label{fig:broken_fm_smallNtrain}
    \end{subfigure}\hfill
    \begin{subfigure}{0.49\textwidth}
        \centering
        \includegraphics[width=\linewidth]{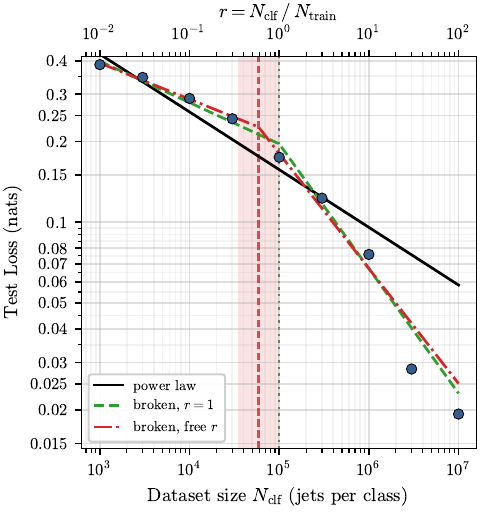}
        \caption{GPT}
        \label{fig:broken_gpt_smallNtrain}
    \end{subfigure}
    \caption{Same as Fig.~\ref{fig:broken} but with $N_{\rm train} = 100$k.}
    \label{fig:ntrain100k}
\end{figure*}

Fig.~\ref{fig:ntrain100k} shows the results. As before, we find that the single and broken power laws both describe the EPiC-FM results similarly well, while for GPT only the broken power law describes the data. For EPiC-FM, the location of the break is again not constrained by the fit, consistent with no break. For GPT, the fitted break is close to $r=1$ as for $N_{\rm train} = 10^6$. Since $N_{\rm train}$ is ten times smaller, the break occurs at a correspondingly smaller $N_{\rm clf}$. This confirms that our finding of a break around $r\sim 1$ for GPT jets was not a coincidence before, and that it truly follows the size of the training dataset rather than a fixed number of classifier training samples.

\begin{table}[h]
\centering
\caption{Same as Table~\ref{tab:training_setup}, but for $N_{\rm train}=10^5$.}
\label{tab:training_setup_100k}
\small
\begin{tabular}{ll}
\toprule
Setting & Value \\
\midrule
LR, EPiC-FM jets            & $2.5\times10^{-4}$ \\
LR, EPiC-FM jets (largest model) & $10^{-4}$ \\
LR, GPT jets                 & $1.5\times10^{-4}$ \\
LR, GPT jets (largest model) & $5\times10^{-5}$  \\
Warmup                          & 5000 steps \\
Weight decay                    & 0.5 \\
Global batch                    & 1024 \\
Phase 1 LR                        & constant LR \\
Phase 2 LR                        & LR/10\\
Phase 3 LR                        & LR/100 \\
\bottomrule
\end{tabular}
\end{table}

\section{Discussion}
\label{sec:discussion}

\subsection{Implications for the fundamental limit of jet tagging}

Our proposed kink test provides a new diagnostic for generative model quality and a new way to pick up memorization artifacts which are otherwise subtle and difficult to detect in high dimensional spaces.  
The result of applying this test to GPT jet generative models has direct implications for attempts to use these models to assess the fundamental limit of jet tagging~\cite{geuskens_fundamental_2025}. 

Benchmarks built from generated samples with tractable likelihoods give an exact NP limit, but that limit includes all structure in the learned density, including structure inherited from the generator's training dataset. Together with Ref.~\cite{pang_surfing_2025}, our results indicate that inherited structure can dominate the NP-optimal separation while remaining largely invisible to classifiers trained on fewer generated jets than the generator saw. A large gap between classifier and NP performance on generated jets can therefore reflect properties of the generator rather than limits of the classifier, and should be paired with a memorization test.

The same point applies to classifier-based evaluations of generative models more broadly. A classifier trained on fewer generated samples than the generator's training dataset is largely insensitive to memorized structure, so tests in this regime can miss it. We have shown this for top versus QCD classification. Whether the same holds for classifiers separating generated from true samples remains to be tested, although the argument of Sec.~\ref{sec:intro} applies there as well. When memorization may matter, classifier-based tests should scan the sample size or use at least as many generated samples as the generator's training dataset.

\subsection{Relation to generative amplification}
Generative amplification asks whether a large generated dataset describes the true underlying distribution better than the training dataset~\cite{butter_ganplifying_2021, calomplification_2022}. It is quantified by the amplification factor $G = N_{\rm equiv}/N_{\rm train}$, where $N_{\rm equiv}$ is the number of true events needed to reach a level of statistical precision able to resolve the  systematic deviations introduced by the generative model.
This level must be measured with a specific test, such as a histogram of an observable or a classifier trained to distinguish generated from true events, and $G$ depends on that choice. Ref.~\cite{bahl_forecasting_2025} found that $G > 1$ for tests that probe specific regions of phase space, while full-phase-space classifier tests tend to give $G \ll 1$ even for state-of-the-art generators.

Two kinds of mismodeling affect $G$. First, mismodeling that does not depend on the training set, for example from limited capacity of the generative network, makes the generated sample worse than the training set and can push $G$ well below one. Second, structure the generator inherits from its training set, such as statistical fluctuations or memorized training events, keeps the generated sample from being better than the training set. A real generator has both, and $G$ measures their combined effect. Since a generator that reproduces its training set exactly has $G = 1$, values well below one indicate that the first kind dominates. Our proposed kink test responds only to the second kind, because only structure tied to the training set introduces a characteristic sample size, $N_{\rm train}$, beyond which new separation becomes learnable. It therefore complements amplification estimates.

In Ref.~\cite{bahl_forecasting_2025}, the full-phase-space amplification factors are well below one and agree whether the generated events are compared with the training set or with an independent holdout set, consistent with mismodeling of the first kind. Their generators are based on conditional flow matching, the same class of model as our EPiC-FM generator, for which we find no break, whereas for the GPT generator we observe a break near $N_{\rm clf} \approx N_{\rm train}$.

\section{Conclusions}
\label{sec:conclusions}

In this work, we have introduced a new ``kink test" that reveals memorization artifacts in generative models. Our test involves training a classifier on samples from the generative model.
The classifier can only resolve memorization artifacts in the generative model if the generator is {\it oversampled}, i.e.\ if the classifier sees more samples from the generator than the generator was originally trained on. Memorization therefore appears as a break in the scaling of the classifier loss with the number of generated training jets, at an oversampling ratio $r=N_{\rm clf}/N_{\rm train}$ of order one.

We applied this test to EPiC-FM and to GPT jet generative models trained on \textsc{JetClass} reference jets. For EPiC-FM, a single power law describes the classifier loss over the full range of oversampling factors. But for GPT, the loss follows a broken power law, and the break lies near $r\approx1$ when its position is left free. These behaviors are robust against different choices of classifier architecture and they persist across classifier model sizes. We also repeated the kink test at a smaller value of $N_{\rm train}$ and showed that the location of the break for GPT tracks $N_{\rm train}$, remaining around $r\approx 1$.

We should stress that the kink test is purely a diagnostic screening tool: if training a classifier on generated jets shows broken power law scaling, this is evidence that the generator has memorized its training data, but the converse is not guaranteed. The absence of a broken power law does not prove that the generator has not memorized its training data. 

Therefore, while our results for GPT provide strong evidence for memorization there, our lack of a broken power law for EPiC-FM must remain inconclusive. It could still be the case that a more powerful classifier could detect memorization given enough oversampling, and that a broken power law could still emerge. 
What the kink test does establish is that any memorized structure in the EPiC-FM samples is much milder and more difficult to detect than that of GPT. This is consistent with the small gap between classifier and NP-optimal performance found for EPiC-FM in Ref.~\cite{pang_surfing_2025}. Comparing EPiC-FM samples directly with its training set, for example with a data-copying test~\cite{meehan_datacopying_2020,bhattacharjee_datacopying_2023}, would provide an independent check.

It is interesting to speculate whether the overfitting and memorization artifacts are a general feature of all GPT-style generative models, or whether they are a general consequence of tokenization more broadly. It would also be interesting to apply the kink test to a much broader range of generative models in HEP (e.g.\ generative models for fast calorimeter simulation \cite{Krause:2024avx}) and beyond. Finally, it would be worthwhile to see whether the scaling behavior found here with classifiers could also be replicated with other downstream tasks, such as regression or generative model training. In that case there could be a broader range of diagnostics for detecting memorization artifacts in generative models.  

\section*{Acknowledgments}

IP, AP and DS are supported by the DOE under Award Number DE-SC0010008.  This research used resources of the National Energy Research
Scientific Computing Center, a DOE Office of Science User Facility
supported by the Office of Science of the U.S. Department of Energy
under Contract No. DE-AC02-05CH11231 using NERSC award
HEP-ERCAP0036658. IP is additionally supported in part by the Shelby Endowment for Distinguished Faculty at the University of Alabama and by Fermilab via Subcontract 737280. This material is based upon work supported by the U.S. Department of Energy, Office of Science, as part of the Genesis Mission National Science and Technology Challenges under Award Number DE-SC0026840.

GK acknowledge funding via the SciFM consortium (05D25GU4) funded by the German Federal Ministry of Research, Technology, and Space (BMFTR) in the ErUM-Data action plan, as well as support from the Deutsche Forschungsgemeinschaft (DFG, German Research Foundation) under the German Excellence Initiative – EXC 2121 Quantum Universe – 390833306.

The authors acknowledge the Office of Advanced Research Computing (OARC) at Rutgers, The State University of New Jersey for providing access to the Amarel cluster and associated research computing resources that have contributed to the results reported here. (URL: \url{https://it.rutgers.edu/research-computing})

Anthropic's Claude LLM assisted in coding and figures. Claude also contributed to the paper text, but all LLM-generated text was carefully vetted  by all of the co-authors and was largely rewritten.

\bibliography{references}

\appendix

\section{Other model sizes}
\label{app:model_sizes}

\begin{figure*}[tbp]
    \centering
    \begin{subfigure}{0.32\textwidth}
        \centering
        \includegraphics[width=\linewidth]{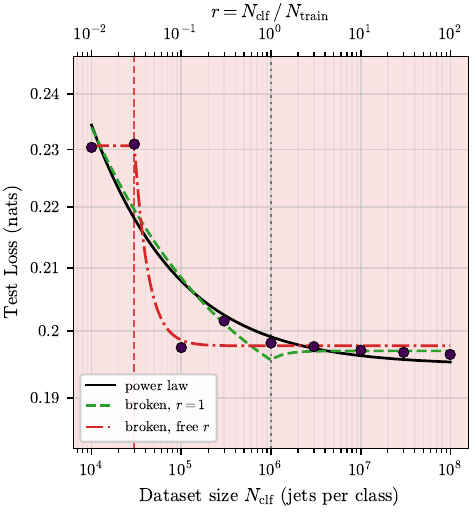}
        \caption{10k non-embedding parameters}
        \label{fig:fm10k}
    \end{subfigure}\hfill
    \begin{subfigure}{0.32\textwidth}
        \centering
        \includegraphics[width=\linewidth]{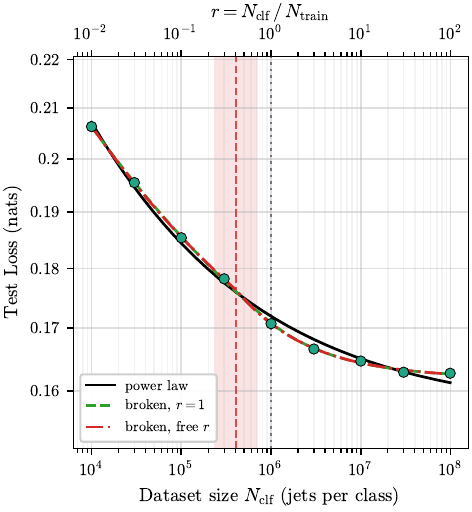}
        \caption{38M non-embedding parameters}
        \label{fig:fm38M}
    \end{subfigure}\hfill
    \begin{subfigure}{0.32\textwidth}
        \centering
        \includegraphics[width=\linewidth]{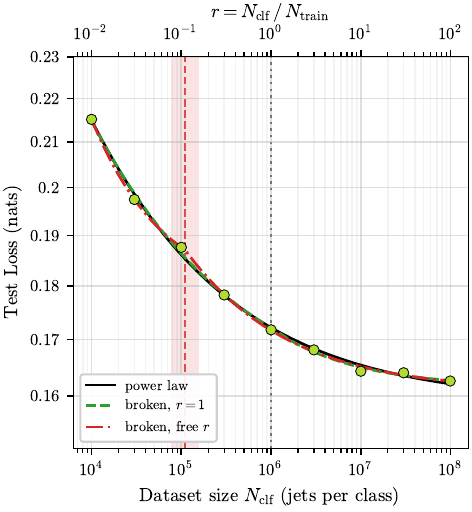}
        \caption{227M non-embedding parameters}
        \label{fig:fm227M}
    \end{subfigure}
    \caption{Test loss as a function of dataset size for classifiers with (a) 10k, (b) 38M and (c) 227M non-embedding parameters trained on EPiC-FM jets, for a generator trained on $N_{\rm train}=10^6$ jets per class.}
    \label{fig:modelsizes_fm}
\end{figure*}

\begin{figure*}[tbp]
    \centering
    \begin{subfigure}{0.32\textwidth}
        \centering
        \includegraphics[width=\linewidth]{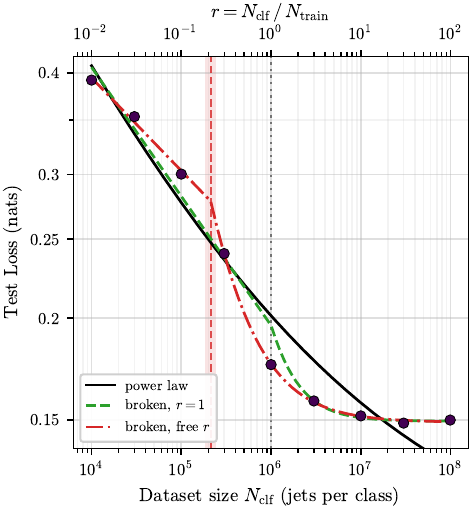}
        \caption{10k non-embedding parameters}
        \label{fig:gpt10k}
    \end{subfigure}\hfill
    \begin{subfigure}{0.32\textwidth}
        \centering
        \includegraphics[width=\linewidth]{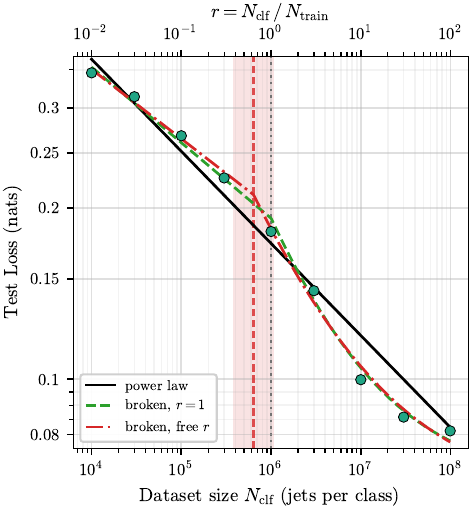}
        \caption{38M non-embedding parameters}
        \label{fig:gpt38M}
    \end{subfigure}\hfill
    \begin{subfigure}{0.32\textwidth}
        \centering
        \includegraphics[width=\linewidth]{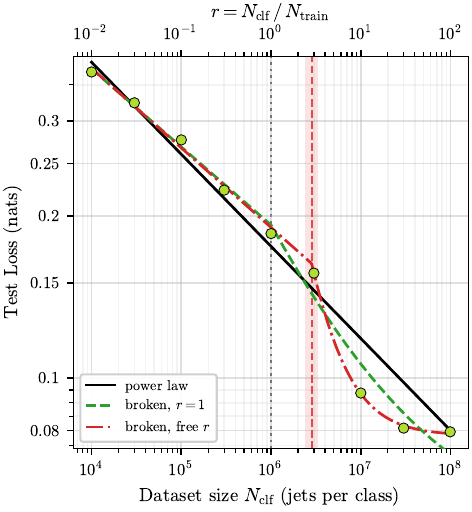}
        \caption{227M non-embedding parameters}
        \label{fig:gpt227M}
    \end{subfigure}
    \caption{Same as Fig.~\ref{fig:modelsizes_fm}, for classifiers trained on GPT jets.}
    \label{fig:modelsizes_gpt}
\end{figure*}

Apart from the classifier with $0.1$M non-embedding parameters shown in Fig.~\ref{fig:broken}, we trained classifiers with 10k, 38M and 227M non-embedding parameters (Table~\ref{tab:models}) at every $N_{\rm clf}$. Figs.~\ref{fig:modelsizes_fm} and~\ref{fig:modelsizes_gpt} show their test losses together with the power-law fit of Eq.~\eqref{eq:pl} and the broken power-law fits of Eqs.~\eqref{eq:bpl} and~\eqref{eq:bpl_cont}. The other classifier sizes show similar observations, where the simple power law explains the EPiC-FM generated jets quite well while a break in the power law is preferred for GPT generated jets at $r \sim 1$. Together with the $0.1$M classifier, these losses are used for the extrapolation to infinite classifier size in Figs.~\ref{fig:modelsizeeg} and~\ref{fig:extrapolated}. This suggests that the GPT jets seems to be more memorized than the EPiC-FM jets.

\begin{table}[h] \centering
\caption{GPT-2 classifier model configurations at different model sizes.}
\label{tab:models}
\begin{tabular}{lrrrr}
\toprule
$N_{\rm non-embed}$& $d_\mathrm{model}$ & Layers & Heads \\
\midrule
10k  & 16   & 3  & 2  \\
0.1M & 48   & 4  & 4 \\
38M  & 512  & 12 & 8 \\
227M & 1024 & 18 & 16 \\
\bottomrule
\end{tabular}
\end{table}

\end{document}